\documentclass[11pt]{article}

\usepackage{amsmath, amssymb, bm}
\usepackage{geometry}
\usepackage{graphicx}
\usepackage[numbers,sort&compress]{natbib}
\usepackage{booktabs}
\usepackage{caption}
\usepackage{xcolor}
\usepackage[colorlinks=true,linkcolor=blue,citecolor=blue,urlcolor=blue]{hyperref}

\newcommand{\kB}{k_{\mathrm B}}
\newcommand{\eps}{\dot\epsilon_{xy}}

\title{\vspace{-1.5cm}\Large \textbf{Nonequilibrium Maxwell-demon NEMD formalism for transport}:\\[0.3em]
\textbf{ Thermal conductivity from heat flow and from viscous heating}}

\author{
Hesam Arabzadeh$^{1*}$,  Brad Lee Holian$^{2\dagger}$ \\[0.5cm]
\normalsize $^{1}$Department of Chemistry, University of Missouri, Columbia, Missouri 65211-7600, USA\\
\normalsize $^{2}$Theoretical Division, Los Alamos National Laboratory, Los Alamos, New Mexico 87545, USA\\[0.5cm]
\normalsize $^{*}$Electronic mail: \href{mailto:hacr6@missouri.edu}{hacr6@missouri.edu}\\
\normalsize $^{\dagger}$Electronic mail: \href{mailto:blhksh@gmail.com}{blhksh@gmail.com} -- Retired
}

\date{}

\begin{document}

\maketitle

\begin{abstract}
A Maxwell demon that divides a periodic fluid into two regions can drive either heat or momentum between them. In our previous work, the demon sheared a dense Lennard-Jones fluid and gave its shear viscosity. Here we obtain the thermal conductivity $\lambda$ of the same fluid in two independent ways. In the first, two Nos\'e--Hoover thermostats hold the regions at different temperatures, and $\lambda$ follows from the heat that the thermostats exchange with the fluid. In the second, no temperature difference is imposed: shear flow heats the fluid unevenly, and the resulting temperature profile gives $\lambda$ at no extra cost. Fourier's law predicts a parabola in each region for the first case and a quartic for the second, and both are observed. Under shear, the temperature is a linear function of the square of the flow velocity, and the slope gives the Prandtl number. The conductivity depends on the width $w$ of the regions much more strongly than the viscosity does: it is 22\% below its large-system limit in our smallest box, where the viscosity is only 2\% below. In the hydrodynamic limit, heat flow gives $\lambda=7.21\pm0.05$ and viscous heating gives $\lambda=7.0\pm0.1$ in units of the pair-potential minimum. With the viscosity from our previous work, the Prandtl number (ratio of shearing to heat-flow diffusivities) is $0.78$, close to the value $2/3$ of a dilute monatomic gas.
\end{abstract}

\section{Introduction}

Nonequilibrium molecular dynamics (NEMD) measures a transport coefficient by driving a fluid into a nonequilibrium steady state (NESS) and recording what it takes to keep it there~\cite{ashurst1975dense}. One way to do so is to divide a periodic cell into two regions and let a Maxwell demon hold a different average in each, while the particles move freely between them~\cite{holian2002simulations}. The demon can act on the flow velocity or on the temperature. The simplest thermal example is a single particle in a two-dimensional cell, with two Nos\'e--Hoover thermostats that hold its motion along $x$ and $y$ at different temperatures, so that heat flows from one direction to the other~\cite{arabzadeh2025chaos,arabzadeh2026heating}.

In Paper~I~\cite{arabzadeh2026demon} the demon held opposite flow velocities in the two regions of a Lennard-Jones (LJ) fluid. The velocity profile turned out to be a parabola in each region, and the work of the demon, the heat removed by the thermostat, and the relaxation of the flow all gave the same shear viscosity. Here we turn to the thermal conductivity $\lambda$ of the same fluid and measure it in two ways.

The first is the thermal counterpart of Paper~I. The demon holds the two regions at different temperatures, and $\lambda$ follows from the heat it must supply and remove. Holian~\cite{holian2002simulations} demonstrated this for two slabs of an LJ solid, with velocity rescaling as the thermostat and a sinusoidal temperature profile assumed. With Nos\'e--Hoover thermostats, the energy balance of the same setup shows that the cold side needs the stronger friction, a basic asymmetry between heating and cooling~\cite{arabzadeh2026heating}. We use Nos\'e--Hoover thermostats~\cite{nose1984molecular,hoover1985canonical,evans1985nose,arabzadeh2025chaos} and derive the profile from Fourier's law.

The second needs no new kind of simulation. A sheared fluid heats itself, more where the strain rate is large and less where it is small, and heat conduction smooths out the difference. The temperature profile that remains is therefore a measure of $\lambda$. Trozzi and Ciccotti~\cite{trozzi1984newton} used this idea for Couette flow between thermal walls. In the demon geometry there are no walls, and every shear run of Paper~I already contains $\lambda$.

The two methods share the fluid, the integrator, and the periodic computational box, but the heat enters in different places and is counted in different ways. Their agreement is a test of both. Section~\ref{sec:theory} derives the two working formulas, Sec.~\ref{sec:protocol} describes the simulations, and Sec.~\ref{sec:results} gives the results. Appendix~\ref{app:derivation} writes out every step of the derivations, and Appendix~\ref{app:correction} corrects the temperature profile shown in Fig.~3 of Paper~I.

\section{Theory}
\label{sec:theory}

The periodic cell has length $L_x=2w$ and is divided into a left region, $-w\le x<0$, and a right region, $0\le x<w$. A particle belongs to the region in which it currently is. All quantities are in units of the pair-potential minimum, $r_0=m=\epsilon=1$, with temperature in $\epsilon/\kB$, time in $t_0=r_0(m/\epsilon)^{1/2}$, and $\lambda$ in $\kB/(r_0t_0)$.

According to Fourier's law, heat flows from hot to cold with the flux
\begin{equation}
q=-\lambda\frac{dT}{dx},
\label{eq:fourier}
\end{equation}
which has units of energy per area and time. When the demon is switched off and the fluid is at rest, the energy density $e$ changes only because the flux carries energy from place to place:
\begin{equation}
\frac{\partial e}{\partial t}=-\frac{\partial q}{\partial x}=\lambda\frac{\partial^2T}{\partial x^2}.
\label{eq:energy}
\end{equation}
This continuity equation describes the relaxation to a uniform temperature. When the demon is on, heat is also supplied locally by the thermostat. As in Paper~I, $\dot Q$ is the rate at which the thermostat adds heat to a region and $V$ is the volume of that region. In the steady state, $e$ is constant and the supply balances conduction:
\begin{equation}
-\lambda\frac{d^2T}{dx^2}=\frac{\dot Q}{V}.
\label{eq:heat}
\end{equation}
In a hot region without flow, for example, the profile curves downward, $d^2T/dx^2<0$. If the demon were switched off, $e$ and $T$ would decrease there; to hold the profile steady, the demon must supply heat, $\dot Q>0$.

\subsection{Heat-flow demon}

The left region is held at the mean temperature $\bar T-\Delta T/2$ and the right region at $\bar T+\Delta T/2$, each by its own Nos\'e--Hoover thermostat:
\begin{equation}
\begin{aligned}
\dot{\mathbf r}&=\mathbf u, \\
m\dot{\mathbf u}&=\mathbf F+m\mathbf g_\pm-\xi_\pm m\mathbf u, \\
\dot\xi_\pm&=\nu_T^2\left(\frac{T_\pm}{\bar T\pm\Delta T/2}-1\right).
\end{aligned}
\label{eq:eom}
\end{equation}
The subscripts $+$ and $-$ denote the right and left regions, $\mathbf F$ is the interparticle force, $\xi_\pm$ are the thermostat variables, and $\nu_T$ is the thermostat rate. The acceleration $\mathbf g_\pm$ keeps the center-of-mass velocity of each region at zero, so that heat is not carried by a net flow. The regional temperature is $T_\pm=\sum_{i\in\pm}m|\mathbf u_i|^2/[3\kB(N_\pm-1)]$.

The thermostats add heat at the rates $\dot Q_\pm=-\xi_\pm\sum_{i\in\pm}m|\mathbf u_i|^2$. In the steady state, the heat removed on the cold side equals the heat supplied on the hot side, $\dot Q_-=-\dot Q_+$, apart from a small amount of energy that the constraint $\mathbf g_\pm$ removes equally from both regions (at most about 5\% of $\dot Q_+$ in our runs). It cancels in the average
\begin{equation}
\dot Q=\tfrac12\left(\langle\dot Q_+\rangle-\langle\dot Q_-\rangle\right).
\label{eq:supply}
\end{equation}
The same balance fixes the ratio of the two friction coefficients,
\begin{equation}
\frac{\langle\xi_+\rangle}{\langle\xi_-\rangle}=-\frac{N_-T_-}{N_+T_+}.
\label{eq:ratio}
\end{equation}
For equal numbers of particles, this is the relation $-T_-/T_+$ derived in Ref.~\cite{arabzadeh2026heating}. In a dense fluid the cold region holds slightly more particles, which weakens the asymmetry.
Taking the heat to be supplied and removed uniformly within each region, at the rates $\pm\dot Q/V$ per unit volume, Eq.~\eqref{eq:heat} gives a parabola in each region,
\begin{equation}
T(x)=\bar T\pm\frac{\dot Q}{V}\,\frac{w^2}{2\lambda}\,\frac{|x|}{w}\left(1-\frac{|x|}{w}\right).
\label{eq:parabola}
\end{equation}
This is the same shape as the velocity profile of Paper~I, because the demon plays the same role in both problems. The difference between the regional means is $\Delta T=(\dot Q/V)\,w^2/(6\lambda)$, and therefore
\begin{equation}
\boxed{\;\lambda=\frac{\dot Q}{V}\,\frac{w^2}{6\,\Delta T}\;}
\label{eq:lambda-heat}
\end{equation}
Only the thermostat heat and the imposed temperature difference enter; the profile itself is not needed. Because the friction acts in proportion to the local temperature, the heat supply is not exactly uniform. By symmetry under exchange of the hot and cold regions, this changes $\lambda$ only at second order in $\Delta T$.

\subsection{Shear demon: viscous heating}

In Paper~I the demon holds the regional flow velocities at $\pm u_p$, and the flow profile is a parabola in each region. With
\begin{equation}
s=1-\frac{2|x|}{w},
\label{eq:s}
\end{equation}
which is zero at the center of a region and $\pm1$ at its edges, the strain rate has the magnitude $|\eps|=6u_p|s|/w$. This flow heats the fluid at the rate $\eta\eps^2$ per unit volume, where $\eta=\rho\nu$ is the shear viscosity. The thermostat removes the same total heat, but uniformly: $\dot Q/V=-\eta\langle\eps^2\rangle<0$, the energy balance of Paper~I. The net supply, which replaces $\dot Q/V$ on the right-hand side of Eq.~\eqref{eq:heat}, is
\begin{equation}
\eta\eps^2+\frac{\dot Q}{V}=\eta\left(\eps^2-\langle\eps^2\rangle\right)=\frac{12\,\eta u_p^2}{w^2}\left(3s^2-1\right):
\label{eq:q-shear}
\end{equation}
the edges of the regions are heated and the centers are cooled. Equation~\eqref{eq:heat} then gives
\begin{equation}
T(s)=T_c+B\left(2s^2-s^4\right),\qquad
\boxed{\;B=\frac{3\,\eta\,u_p^2}{4\lambda}\;}
\label{eq:quartic}
\end{equation}
where $T_c$ is the temperature at the center of a region and $B$ is the temperature difference between edge and center. The width $w$ has canceled. The signal does not shrink in wider boxes, although the strain rate does.

The profile takes its simplest form when position is eliminated altogether. The flow velocity has the magnitude $|u_y|=\tfrac32u_p(1-s^2)$, and $2s^2-s^4=1-(1-s^2)^2$. Equation~\eqref{eq:quartic} is therefore the same as
\begin{equation}
\boxed{\;T=T_{\rm edge}-\frac{\eta}{3\lambda}\,u_y^2\;}
\label{eq:u2}
\end{equation}
where $T_{\rm edge}=T_c+B$ is the temperature at the edges, where the fluid is at rest. The temperature is a linear function of the square of the flow velocity: the slow layers are hot and the fast layers are cool. Neither $w$ nor $u_p$ appears, and the slope is a property of the fluid alone. Quadratic relations between temperature and velocity are well known for compressible boundary layers~\cite{chen2025temperature}. The factor $1/3$ is specific to the demon, which drives the flow with a uniform force while the thermostat cools it uniformly. In simple shear between walls, with no cooling inside the fluid, the same argument gives $1/2$ (Appendix~\ref{app:derivation}).

To use the whole profile, and to allow for the small departure of the measured flow from a parabola, we take one Fourier component of Eq.~\eqref{eq:heat} instead of fitting $B$. With $k=2\pi/w$,
\begin{equation}
\lambda=\frac{1}{k^2}\left(\frac{S_1}{T_1}-3\rho\kB\langle\xi\rangle\right),
\label{eq:lambda-shear}
\end{equation}
where $S_1$ and $T_1$ are the amplitudes of $\cos kx$ in the viscous heating $-P_{xy}\eps$ and in $T(x)$. The heating is computed from the measured flow profile and demon acceleration. The last term accounts for a thermostat that removes slightly more heat where the fluid is hotter; it lowers $\lambda$ by about 3\%.

\subsection{Prandtl number}

The Prandtl number $\mathrm{Pr}=\nu/\alpha$ compares the diffusion of momentum with that of heat, where $\alpha=\lambda/(\rho c_p)$ is the thermal diffusivity and $c_p$ is the heat capacity per particle at constant pressure:
\begin{equation}
\mathrm{Pr}=\frac{\eta\,c_p}{m\lambda}.
\label{eq:pr}
\end{equation}
The cell has constant volume, but $c_p$ is the appropriate heat capacity. The density is free to adjust along $x$, so that the pressure becomes uniform across the cell. With Eq.~\eqref{eq:u2},
\begin{equation}
c_pT+\frac{\mathrm{Pr}}{3}\,mu_y^2=\text{const}.
\label{eq:u2pr}
\end{equation}
The slope of $T$ against $u_y^2$ is $-m\mathrm{Pr}/(3c_p)$, so viscous heating measures the Prandtl number directly.

\section{Simulations}
\label{sec:protocol}

The fluid is that of Paper~I: particles interacting through the LJ potential with a cubic-spline tail, at density $\rho=0.99$ and temperature $2.75$. This is about three times the critical temperature of this potential, $0.885$ in the same units~\cite{hafskjold2019spline}. The equations of motion are integrated with the leapfrog scheme of Paper~I~\cite{holian1995thermostatted,arabzadeh2026heating}, with a time step of $0.001$ and $\nu_T=10.36$. The driving here is steady, so the thermostat resonance that we found for cyclic compression~\cite{arabzadeh2026hidden} does not arise. Every run in this section except the size series of Paper~I covers $10^8$ steps, or $10^5t_0$.

\textit{Heat flow.} Seventeen runs cover three questions. Runs with $N=1872$ and $\Delta T=0.1$, $0.2$, and $0.4$ test linearity. Six cubic boxes from $N=512$ to $8000$ and elongated boxes with $L_y=L_z=9.56$ and up to $N=8781$ test the size dependence. Three of the runs, at $\bar T=2.69$, test the temperature dependence. The first $500t_0$ are discarded.

\textit{Shear.} We analyzed the size series and the strain-rate scan of Paper~I, together with three new runs at $N=1872$ and eight in elongated boxes with $N=1404$ to $5616$. Paper~I measured the thermostat temperature relative to the imposed velocities $\pm u_p$. All but one of the new runs measure it relative to the local flow velocity instead; Appendix~\ref{app:correction} compares the two. In all, 63 runs have $u_p/w<0.15$ and are used in the fits.

\textit{Temperature profiles.} Profiles are averaged in slabs of width $\Delta x\simeq0.52$, with velocities taken relative to the mean velocity of the slab. Two corrections are needed. Subtracting that mean removes one of the $N_s\simeq47$ degrees of freedom per direction, so the temperature is multiplied by $N_s/(N_s-1)$. Under shear, the flow velocity also varies within a slab, which adds $(\eps\Delta x)^2/12$ to the variance of $u_y$; this is subtracted.

\textit{Uncertainties.} Errors are one standard error. For the thermostat heat, we use blocks of $1000t_0$, whose averages are uncorrelated. Shorter blocks overestimate the error, by up to a factor of four in the widest box, because an excess of heat taken up by a thermostat is soon given back. For profiles, we use 20 blocks. In the size series of Paper~I, the scatter between repeated runs is larger than the block errors, which are therefore multiplied by $(\chi^2/\mathrm{dof})^{1/2}$ of their own fit.

\section{Results}
\label{sec:results}

\begin{figure}[t]
\centering
\includegraphics[width=\linewidth]{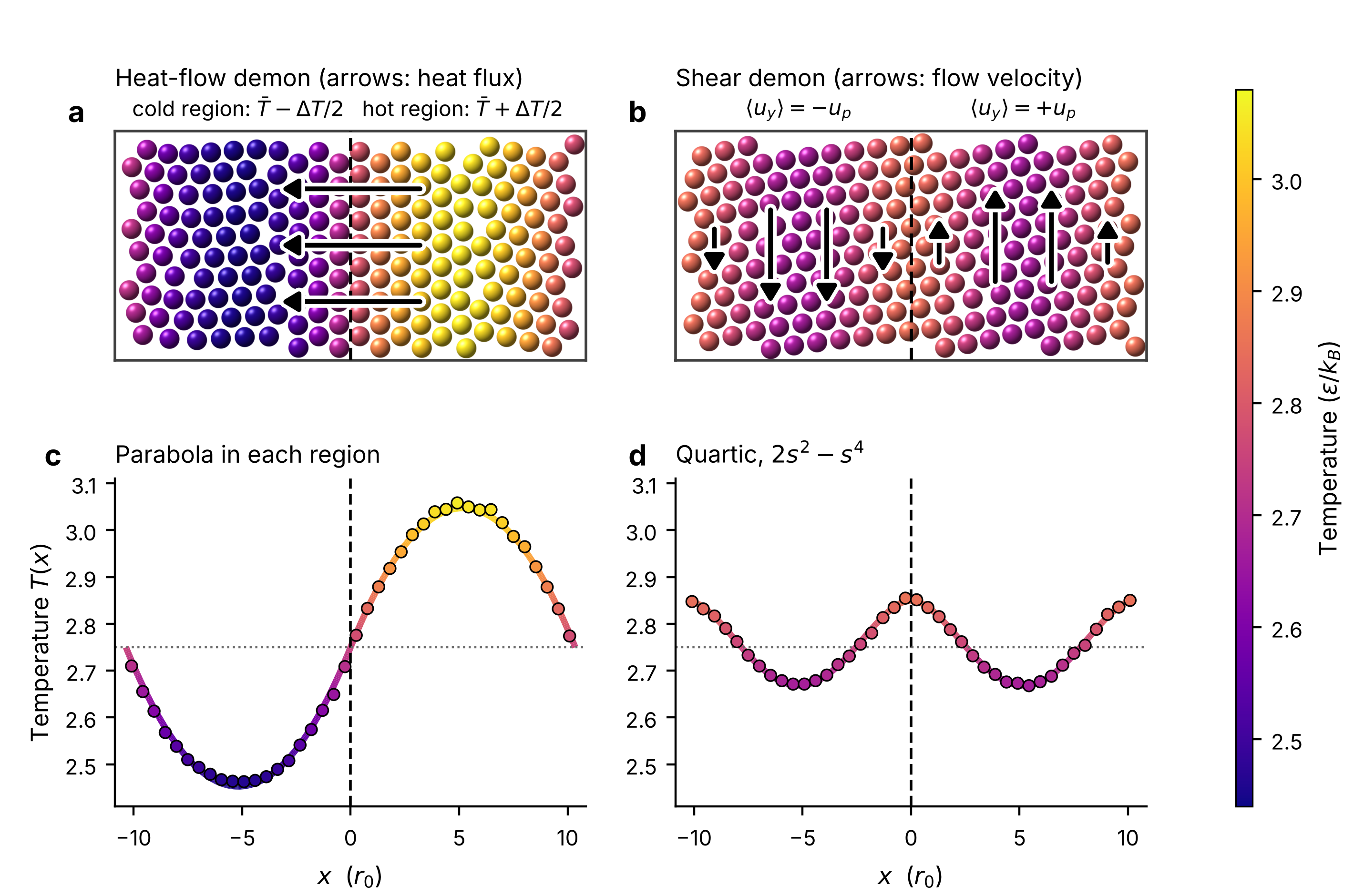}
\caption{The two demons. (a)~The heat-flow demon holds the left region cold and the right region hot. (b)~The shear demon holds opposite average flow velocities and no temperature difference. Spheres are drawn at random positions and colored by the temperature measured at that $x$. (c)~Temperature profile for heat flow with $\Delta T=0.4$, and the parabola of Eq.~\eqref{eq:parabola}. (d)~Temperature profile from viscous heating at $u_p=1$, and the quartic of Eq.~\eqref{eq:quartic}. Both runs have $N=1872$; the amplitude and offset of the curves are fitted.}
\label{fig:demons}
\end{figure}

\subsection{Heat flow}

\begin{figure}[t]
\centering
\includegraphics[width=\linewidth]{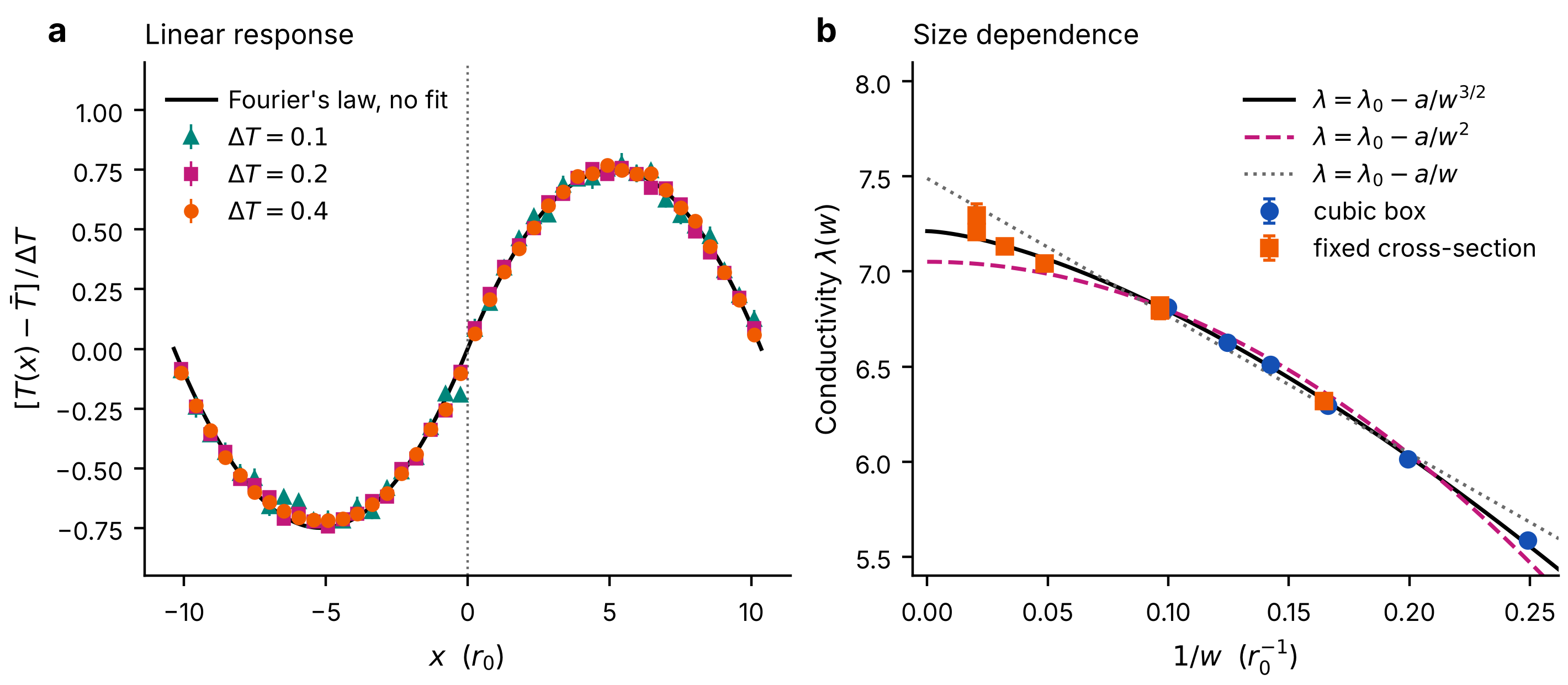}
\caption{Heat-flow demon. (a)~Temperature profiles for three imposed differences, scaled by $\Delta T$ ($N=1872$). The curve is Fourier's law with no fitted parameter. (b)~Conductivity against the inverse width of a region, with three size laws fitted to all runs at $\bar T=2.75$. ``Fixed cross-section'' denotes the elongated boxes.}
\label{fig:heat}
\end{figure}

Figure~\ref{fig:demons}(c) shows the temperature profile for the largest temperature difference. It follows the parabola in each region to within $0.02$. Figure~\ref{fig:heat}(a) shows the profiles for three temperature differences divided by $\Delta T$. They fall on one curve, $3(|x|/w)(1-|x|/w)$, which contains no fitted parameter. The conductivity from Eq.~\eqref{eq:lambda-heat} is $6.79\pm0.04$, $6.82\pm0.02$, and $6.80\pm0.01$ for $\Delta T=0.1$, $0.2$, and $0.4$: the response is linear. The friction coefficients follow Eq.~\eqref{eq:ratio}: for $N=8000$ and $\Delta T=0.2$ their ratio is $-0.961$, against a predicted $-0.955$. Lowering the mean temperature from $2.75$ to $2.69$ changes $\lambda$ by only $0.5\%$.

\begin{table}[t]
\centering
\caption{Thermal conductivity from the heat-flow demon at $\rho=0.99$. Parentheses give the standard error in the last digits.}
\label{tab:heat}
\begin{tabular}{lrrrrll}
\toprule
Box & $N$ & $w$ & $L_y=L_z$ & $\bar T$ & $\Delta T$ & $\lambda(w)$ \\
\midrule
Cubic & 512 & 4.013 & 8.027 & 2.75 & 0.2 & 5.587(16) \\
Cubic & 1000 & 5.017 & 10.034 & 2.75 & 0.2 & 6.014(16) \\
Cubic & 1728 & 6.020 & 12.040 & 2.75 & 0.2 & 6.294(12) \\
Cubic & 2744 & 7.024 & 14.047 & 2.75 & 0.2 & 6.510(12) \\
Cubic & 4096 & 8.027 & 16.054 & 2.75 & 0.2 & 6.628(12) \\
Cubic & 8000 & 10.034 & 20.067 & 2.75 & 0.2 & 6.811(11) \\
\midrule
Elongated & 1099 & 6.076 & 9.558 & 2.75 & 0.2 & 6.319(16) \\
Elongated & 1872 & 10.350 & 9.558 & 2.75 & 0.1 & 6.794(41) \\
Elongated & 1872 & 10.350 & 9.558 & 2.75 & 0.2 & 6.820(21) \\
Elongated & 1872 & 10.350 & 9.558 & 2.75 & 0.4 & 6.799(10) \\
Elongated & 3706 & 20.490 & 9.558 & 2.75 & 0.2 & 7.041(34) \\
Elongated & 5616 & 31.050 & 9.558 & 2.75 & 0.4 & 7.133(18) \\
Elongated & 8781 & 48.549 & 9.558 & 2.75 & 0.2 & 7.294(61) \\
Elongated & 8781 & 48.549 & 9.558 & 2.75 & 0.4 & 7.208(24) \\
\midrule
Elongated & 1872 & 10.350 & 9.558 & 2.69 & 0.1 & 6.743(38) \\
Elongated & 1872 & 10.350 & 9.558 & 2.69 & 0.2 & 6.729(22) \\
Elongated & 1872 & 10.350 & 9.558 & 2.69 & 0.4 & 6.777(12) \\
\bottomrule
\end{tabular}
\end{table}

\subsection{Hydrodynamic limit}

Table~\ref{tab:heat} and Fig.~\ref{fig:heat}(b) show that $\lambda$ rises by about 30\% as the boxes grow. The width $w$ controls the size effect. Cubic and elongated boxes of the same width agree, for example $N=8000$ and $N=1872$ at $w\simeq10$, although their cross-sections differ by a factor of four.

To reach the hydrodynamic limit, one needs a law for the approach. Table~\ref{tab:laws} compares several. The data strongly favor $w^{-3/2}$, or $N^{-1/2}$ in cubic boxes, which Bugel and Galliero~\cite{bugel2008conductivity} also found for the full LJ fluid. Corrections proportional to $w^{-1/2}$, $w^{-1}$, and $w^{-2}$ are ruled out. The two widest boxes provide a direct test. Fits of the $w^{-3/2}$ law to the boxes with $w\le20.5$ predict $7.13$ for $w=31.05$ and $7.17$ for $w=48.55$; the simulations give $7.13\pm0.02$ and $7.21\pm0.02$. The other two laws miss both: $1/w$ predicts $7.33$ and $7.42$, and $1/w^2$ predicts $7.0$ for both. The $w^{-3/2}$ law extrapolates to $7.21$. We quote an error that also covers the fit with a free exponent (footnote of Table~\ref{tab:laws}):
\begin{equation}
\lambda=7.21\pm0.05\qquad\text{(heat flow)}.
\end{equation}

\begin{table}[t]
\centering
\caption{Size laws fitted to the fourteen heat-flow runs at $\bar T=2.75$. The last column gives the equivalent scaling in cubic boxes.}
\label{tab:laws}
\begin{tabular}{llll}
\toprule
Law & $\lambda_0$ & $\chi^2/\mathrm{dof}$ & Cubic boxes \\
\midrule
$\lambda=\lambda_0-a\,w^{-1/2}$ & -- & $902/12$ & $N^{-1/6}$ \\
$\lambda=\lambda_0-a\,w^{-1}$ & $7.49\pm0.01$ & $177/12$ & $N^{-1/3}$ \\
$\lambda=\lambda_0-a\,w^{-3/2}$ & $7.21\pm0.01$\,\textsuperscript{a} & $19/12$ & $N^{-1/2}$ \\
$\lambda=\lambda_0-a\,w^{-2}$ & $7.05\pm0.01$ & $201/12$ & $N^{-2/3}$ \\
\bottomrule
\end{tabular}

\smallskip
{\footnotesize \textsuperscript{a} With the exponent left free, $\lambda=\lambda_0-a\,w^{-p}$ gives $p=1.43\pm0.04$ and $\lambda_0=7.24\pm0.02$ ($\chi^2/\mathrm{dof}=16/11$).}
\end{table}

The viscosity of Paper~I behaves differently. Its total size effect is only 2--3\%, and it follows $N^{-1/3}$ better than $N^{-1/2}$. The size effect on the conductivity is ten times larger. Part of the heat is carried by the particles as they move, and in the LJ fluid this part is about twice as sensitive to system size as the part transmitted by collisions~\cite{bugel2008conductivity}. The effect grows with temperature and shrinks with density~\cite{bugel2008conductivity}, so it should be large at our supercritical state. For an LJ liquid near the triple point, in contrast, Allen and Li~\cite{allen2014nonlocal} found a conductivity so local that it hardly depends on wavelength.

\subsection{Viscous heating}

Figure~\ref{fig:demons}(d) shows the temperature profile under shear at $u_p=1$. The fluid is hottest at the edges of the regions, where the strain rate is largest, and coolest at their centers. The quartic of Eq.~\eqref{eq:quartic} fits within the statistical error, with $B=0.181\pm0.001$. A cosine, the slowest mode of heat conduction, does not ($\chi^2/\mathrm{dof}=4.0$ against $0.9$).

\begin{figure}[t]
\centering
\includegraphics[width=0.68\linewidth]{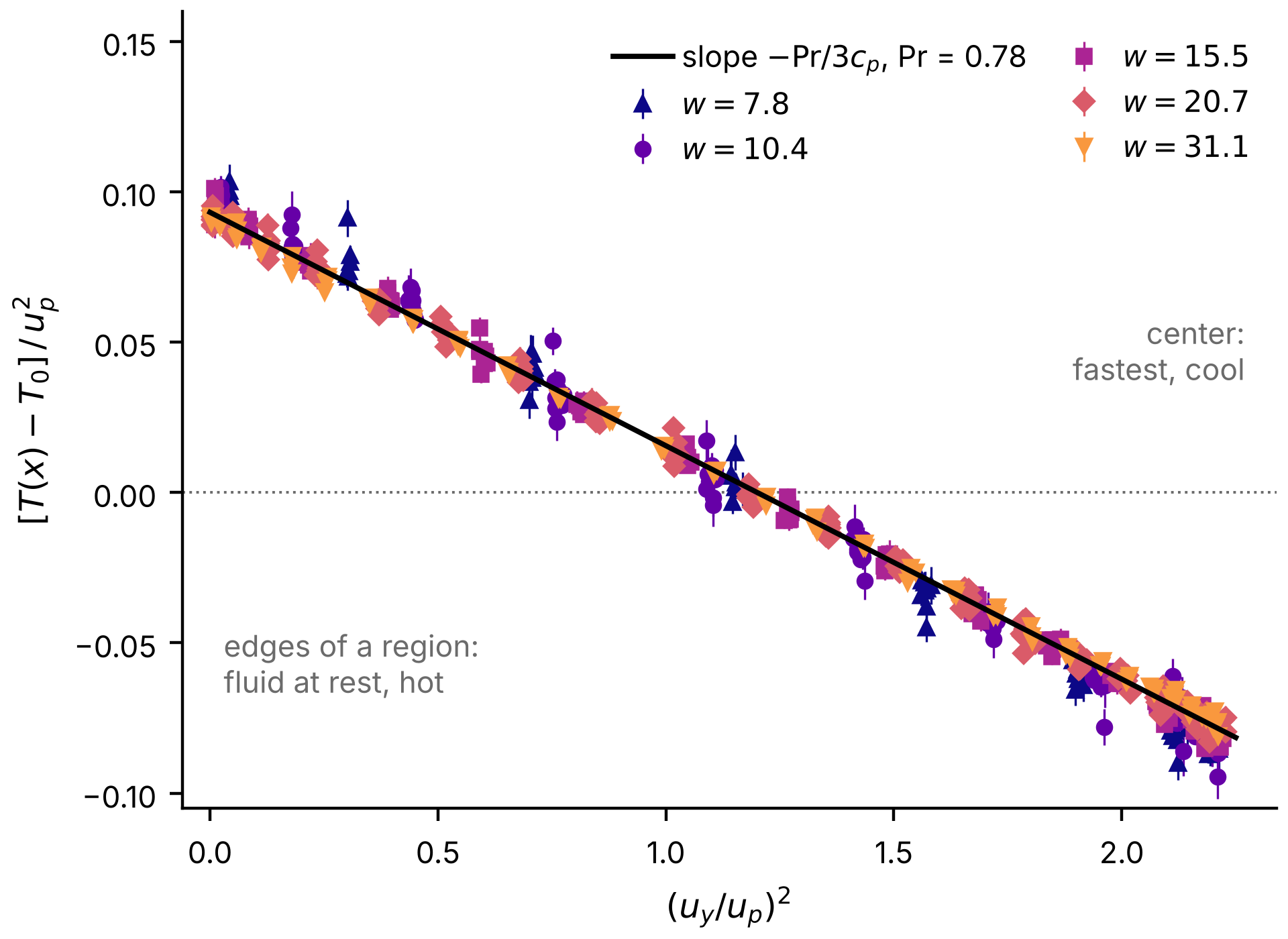}
\caption{Viscous heating: temperature against the square of the flow velocity, for ten shear runs. $T_0$ is the mean temperature of the run. The line is Eq.~\eqref{eq:u2pr} with $\mathrm{Pr}=0.78$ and $c_p=3.35\,\kB$; it is not fitted to the points.}
\label{fig:u2}
\end{figure}

Figure~\ref{fig:u2} plots the same temperatures against the square of the measured flow velocity, for ten runs with five widths and four drive velocities. As Eq.~\eqref{eq:u2} predicts, the points fall on straight lines, and scaling by $u_p^2$ brings the ten runs together. In every run a line describes the temperature to within $0.011$, over ranges of up to $0.4$. The line in the figure is not fitted to the points: its slope is Eq.~\eqref{eq:u2pr} with $\mathrm{Pr}=0.78$, obtained below from heat flow and the viscosity of Paper~I. Fitted slopes give $\mathrm{Pr}$ from $0.86$ in the narrowest box to $0.76$ in the widest, the same size effect as in $\lambda$. A plot of temperature against velocity squared thus gives $\eta/\lambda$ without measuring a heat flux.

\begin{figure}[t]
\centering
\includegraphics[width=\linewidth]{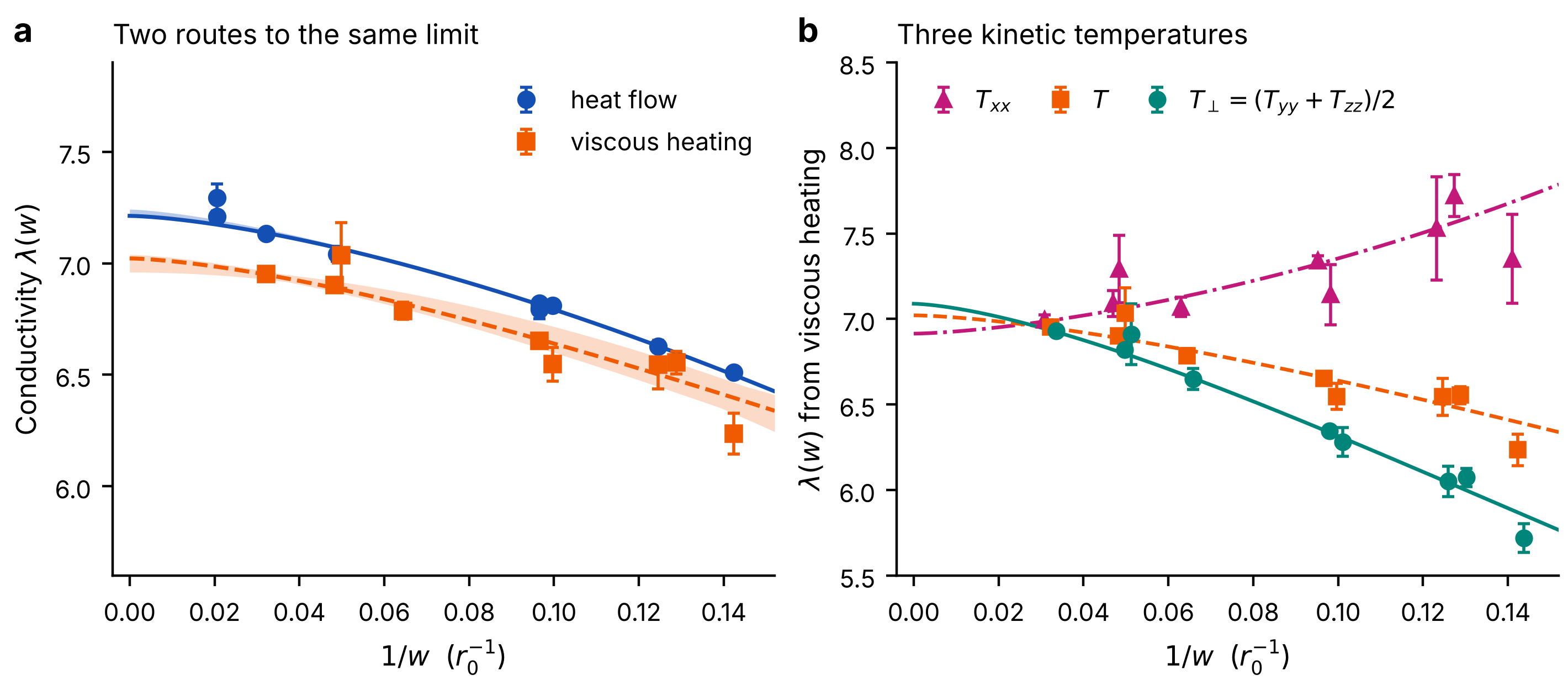}
\caption{(a)~Conductivity from heat flow and from viscous heating against inverse width. Viscous-heating values are extrapolated to zero strain rate. Lines are fits with $1/w^{3/2}$; bands show the spread between size laws ($1/w^{3/2}$ and free exponent for heat flow; $1/w^{3/2}$ and $1/w^2$, with the error of the fit, for viscous heating). (b)~Conductivity from viscous heating when the temperature is defined by motion along $x$ ($T_{xx}$), across $x$ ($T_\perp$), or in all three directions ($T$). Lines are fits with $1/w^{3/2}$.}
\label{fig:routes}
\end{figure}

The measured temperature differences are proportional to $1/\lambda$, so we fitted the 63 runs in that form:
\begin{equation}
\frac1\lambda=\frac1{\lambda_0}+\frac{A}{w^{\,p}}+c\left(\frac{u_p}{w}\right)^2,
\label{eq:fit-shear}
\end{equation}
where the last term removes the dependence on strain rate. Table~\ref{tab:shear} lists the results at zero strain rate for each width, and Fig.~\ref{fig:routes}(a) compares them with heat flow. These data do not select $p$: the limits are $7.13\pm0.03$, $7.02\pm0.02$, and $6.98\pm0.02$ for $p=1$, $3/2$, and $2$, with nearly equal quality of fit. We quote
\begin{equation}
\lambda=7.0\pm0.1\qquad\text{(viscous heating)}.
\end{equation}
The two routes agree to about 3\%, both at finite width and in the hydrodynamic limit. Viscous heating is consistently the lower of the two: $6.65\pm0.02$ against $6.80\pm0.01$ at $w=10.35$, and $6.95\pm0.02$ against $7.13\pm0.02$ at $w=31.05$. This small offset is larger than the statistical errors, and we have not identified its origin.

\begin{table}[t]
\centering
\caption{Thermal conductivity from viscous heating, corrected to zero strain rate with Eq.~\eqref{eq:fit-shear} ($p=3/2$). $T_{xx}$ is the temperature along $x$, $T_\perp=(T_{yy}+T_{zz})/2$, and $T$ is the average of all three directions.}
\label{tab:shear}
\begin{tabular}{rrrlll}
\toprule
$w$ & $N$ & Runs & $\lambda$ from $T$ & $\lambda$ from $T_\perp$ & $\lambda$ from $T_{xx}$ \\
\midrule
7.02 & 2744 & 5 & 6.24(9) & 5.72(8) & 7.35(26) \\
7.76 & 1402, 1404 & 8 & 6.55(5) & 6.07(5) & 7.72(12) \\
8.03 & 4096 & 5 & 6.55(11) & 6.05(9) & 7.53(30) \\
10.03 & 8000 & 1 & 6.55(8) & 6.28(8) & 7.14(18) \\
10.35 & 1312--4017 & 18 & 6.65(2) & 6.35(2) & 7.34(3) \\
15.53 & 2804, 2808 & 11 & 6.79(4) & 6.65(6) & 7.07(6) \\
20.07 & 64000 & 1 & 7.03(15) & 6.91(18) & 7.29(20) \\
20.70 & 3744 & 2 & 6.90(3) & 6.82(2) & 7.09(8) \\
31.05 & 5616 & 1 & 6.95(2) & 6.93(2) & 7.00(3) \\
\bottomrule
\end{tabular}
\end{table}

\subsection{Which temperature?}

Under shear, the kinetic temperature is not the same in all directions, as is well known from strong shock waves~\cite{holian2024shockwave}. The difference is small here, but $\lambda$ is obtained from temperature differences that are themselves small. Figure~\ref{fig:routes}(b) shows what happens when Fourier's law is applied to the temperature along the gradient, $T_{xx}$, or across it, $T_\perp$. In narrow boxes the results differ by more than 25\%. As the boxes widen, the three definitions converge. At $w=31.05$ they agree within 1\%, and their limits are $6.91\pm0.03$ for $T_{xx}$, $7.02\pm0.02$ for $T$, and $7.09\pm0.02$ for $T_\perp$ ($p=3/2$). In the hydrodynamic limit, the choice of temperature no longer matters.

\subsection{Comparison with the literature and the Prandtl number}

We compare with the full LJ fluid, whose attraction reaches somewhat farther than that of the spline potential. There, the correlation of Bugel and Galliero~\cite{bugel2008conductivity}, which includes a correction for system size, gives $7.35$ at our density and temperature. The entropy-scaling correlation of Bell \textit{et al.}~\cite{bell2019entropy}, evaluated with the excess entropy of our fluid ($-1.80\,\kB$ per particle), gives $7.1$. Both agree with our values within about 5\%. (Published values in units of $\sigma$ are multiplied by $2^{1/3}$ to convert them to units of $r_0$.) Near the triple point the conductivity is larger, $8.8$~\cite{viscardy2007conductivity}.

For the Prandtl number we need $c_p$. Equilibrium runs of 1000 particles at neighboring temperatures and densities give $c_v=2.00\,\kB$ and $c_p=3.35\,\kB$ per particle. With $\nu=1.69\pm0.01$ from Paper~I and $\lambda=7.21\pm0.05$, the thermal diffusivity is $\alpha=2.17$ and
\begin{equation}
\mathrm{Pr}=0.78\pm0.01 .
\end{equation}
A dilute monatomic gas has $\mathrm{Pr}\simeq2/3$, and liquid argon, the classic LJ liquid, has $\mathrm{Pr}\simeq2.4$ at its triple point~\cite{tegeler1999argon,lemmon2004transport}. Although it is dense, our fluid resembles the gas: momentum and heat diffuse at nearly the same rate. In the liquid, momentum diffuses faster than heat.

\section{Conclusions}

One construction, a demon that maintains different averages in two regions of a periodic cell, gives both the viscosity and the thermal conductivity of a dense fluid. When the demon holds two temperatures, the heat exchanged with the thermostats gives $\lambda$ through Eq.~\eqref{eq:lambda-heat}. When it holds two flow velocities, viscous heating gives $\lambda$ through Eq.~\eqref{eq:quartic}, from the same run that gives $\nu$. The predicted profiles, a parabola and a quartic, are both observed. The quartic has a simpler form: under shear, the temperature is linear in the square of the flow velocity, Eq.~\eqref{eq:u2}, with a slope that depends only on the fluid.

In the hydrodynamic limit, the two routes give $7.21\pm0.05$ and $7.0\pm0.1$. Reaching that limit matters more for heat than for momentum: in a cubic box of 512 particles, the conductivity is 22\% too low and the viscosity only 2\%. For this fluid the approach follows $w^{-3/2}$ and is governed by the width of the regions, not by the number of particles, so elongated boxes are the economical choice.

Heat flow is the more precise route, but viscous heating comes free with every shear simulation. Its amplitude does not depend on the box width, and it measures the Prandtl number directly. Longitudinal viscosity is the remaining transport coefficient that the demon can reach.

%

\section*{Data Availability}
The data that support the findings of this study are available within the article. All results were generated by direct numerical simulations using equations and methods fully specified in the article.

\appendix
\renewcommand{\thesection}{\Alph{section}}

\section{Derivation of the two profiles}
\label{app:derivation}

\subsection{Heat flow}

In the right region the thermostat supplies heat uniformly, at the rate $+\dot Q/V$ per unit volume. There is no flow, and Eq.~\eqref{eq:heat} becomes
\begin{equation}
\frac{d^2T}{dx^2}=-\frac{\dot Q}{V\lambda}.
\end{equation}
Integrating twice,
\begin{equation}
\frac{dT}{dx}=-\frac{\dot Q}{V\lambda}x+C_1,\qquad
T(x)=-\frac{\dot Q}{2V\lambda}x^2+C_1x+C_2 .
\end{equation}
The left region is the mirror image with the opposite sign of the supply. The temperature is continuous and antisymmetric about $\bar T$, so $T(0)=\bar T$ and, by periodicity, $T(w)=\bar T$. The first condition gives $C_2=\bar T$. The second gives
\begin{equation}
-\frac{\dot Qw^2}{2V\lambda}+C_1w=0
\quad\Rightarrow\quad
C_1=\frac{\dot Qw}{2V\lambda}.
\end{equation}
Hence
\begin{equation}
T(x)=\bar T+\frac{\dot Q}{2V\lambda}\left(wx-x^2\right)
=\bar T+\frac{\dot Qw^2}{2V\lambda}\,\frac{x}{w}\left(1-\frac{x}{w}\right),
\end{equation}
which is Eq.~\eqref{eq:parabola}. The mean over the right region is
\begin{align}
\langle T\rangle_+
&=\bar T+\frac{\dot Q}{2V\lambda}\,\frac1w\int_0^w\left(wx-x^2\right)dx\\
&=\bar T+\frac{\dot Q}{2V\lambda}\,\frac1w\left(\frac{w^3}{2}-\frac{w^3}{3}\right)\\
&=\bar T+\frac{\dot Qw^2}{12V\lambda}.
\end{align}
The mean over the left region is $\bar T-\dot Qw^2/(12V\lambda)$. The difference is
\begin{equation}
\Delta T=\langle T\rangle_+-\langle T\rangle_-=\frac{\dot Qw^2}{6V\lambda}
\quad\Rightarrow\quad
\lambda=\frac{\dot Qw^2}{6V\,\Delta T}.
\end{equation}
Eliminating $\dot Q/(V\lambda)$ gives the scaled profile of Fig.~\ref{fig:heat}(a), $(T-\bar T)/\Delta T=3(x/w)(1-x/w)$.

\subsection{Viscous heating}

The flow in the right region is $u_y=6u_p(x/w)(1-x/w)$, so that
\begin{equation}
\eps=\frac{du_y}{dx}=\frac{6u_p}{w}\left(1-\frac{2x}{w}\right)=\frac{6u_p}{w}\,s .
\end{equation}
The viscous heating and its average over the region are
\begin{equation}
\eta\eps^2=\frac{36\,\eta u_p^2}{w^2}\,s^2,\qquad
\eta\langle\eps^2\rangle=\frac{36\,\eta u_p^2}{w^2}\cdot\frac12\int_{-1}^{1}s^2ds=\frac{12\,\eta u_p^2}{w^2}.
\end{equation}
The thermostat removes the average, and the net supply is
\begin{equation}
\eta\eps^2+\frac{\dot Q}{V}=\frac{36\,\eta u_p^2}{w^2}s^2-\frac{12\,\eta u_p^2}{w^2}=\frac{12\,\eta u_p^2}{w^2}\left(3s^2-1\right).
\end{equation}
From $s=1-2x/w$, $ds/dx=-2/w$ and
\begin{equation}
\frac{d^2T}{dx^2}=\left(\frac{ds}{dx}\right)^2\frac{d^2T}{ds^2}=\frac{4}{w^2}\frac{d^2T}{ds^2}.
\end{equation}
Equation~\eqref{eq:heat} becomes
\begin{equation}
-\frac{4\lambda}{w^2}\frac{d^2T}{ds^2}=\frac{12\,\eta u_p^2}{w^2}\left(3s^2-1\right)
\quad\Rightarrow\quad
\frac{d^2T}{ds^2}=\frac{3\,\eta u_p^2}{\lambda}\left(1-3s^2\right),
\end{equation}
and $w$ drops out. Integrating once,
\begin{equation}
\frac{dT}{ds}=\frac{3\,\eta u_p^2}{\lambda}\left(s-s^3\right)+C_1 .
\end{equation}
The profile is symmetric about the center of the region, so $dT/ds=0$ at $s=0$ and $C_1=0$. The slope then vanishes at the edges $s=\pm1$ as well, as it must, because the neighboring region is the mirror image and no heat crosses the boundary. Integrating again,
\begin{align}
T(s)&=T_c+\frac{3\,\eta u_p^2}{\lambda}\left(\frac{s^2}{2}-\frac{s^4}{4}\right)\\
&=T_c+\frac{3\,\eta u_p^2}{4\lambda}\left(2s^2-s^4\right),
\end{align}
which is Eq.~\eqref{eq:quartic}. At the edge, $2s^2-s^4=1$, so that $B$ is the temperature difference between edge and center.

\subsection{Temperature and flow velocity}

From $s=1-2x/w$, $x/w=(1-s)/2$ and $1-x/w=(1+s)/2$. The flow velocity is
\begin{equation}
u_y=6u_p\cdot\frac{1-s}{2}\cdot\frac{1+s}{2}=\frac32u_p\left(1-s^2\right)
\quad\Rightarrow\quad
\left(1-s^2\right)^2=\frac{4u_y^2}{9u_p^2}.
\end{equation}
Completing the square in the quartic,
\begin{equation}
2s^2-s^4=1-\left(1-2s^2+s^4\right)=1-\left(1-s^2\right)^2,
\end{equation}
so that
\begin{align}
T&=T_c+B-B\left(1-s^2\right)^2\\
&=T_{\rm edge}-\frac{3\,\eta u_p^2}{4\lambda}\cdot\frac{4u_y^2}{9u_p^2}\\
&=T_{\rm edge}-\frac{\eta}{3\lambda}\,u_y^2,
\end{align}
which is Eq.~\eqref{eq:u2}. For comparison, in simple shear between walls, $u_y=\gamma x$ with constant $\gamma$, and no heat is removed inside the fluid. Then $\lambda\,d^2T/dx^2=-\eta\gamma^2$, while $d^2u_y^2/dx^2=2\gamma^2$. Hence $T+(\eta/2\lambda)u_y^2$ is linear in $x$, with $1/2$ in place of $1/3$.

\subsection{Fourier component}

Let the viscous heating per unit volume be $h(x)$ and let the thermostat remove heat at the rate $3\rho\kB\langle\xi\rangle T(x)$. Then
\begin{equation}
-\lambda\frac{d^2T}{dx^2}=h(x)-3\rho\kB\langle\xi\rangle T(x).
\end{equation}
Multiply by $(2/w)\cos kx$ with $k=2\pi/w$ and integrate over one region. Because $dT/dx$ vanishes at both edges, two integrations by parts give
\begin{equation}
-\frac2w\int_0^w\frac{d^2T}{dx^2}\cos kx\,dx=k^2\,\frac2w\int_0^wT\cos kx\,dx=k^2T_1,
\end{equation}
and therefore
\begin{equation}
\lambda k^2T_1=S_1-3\rho\kB\langle\xi\rangle T_1
\quad\Rightarrow\quad
\lambda=\frac1{k^2}\left(\frac{S_1}{T_1}-3\rho\kB\langle\xi\rangle\right).
\end{equation}

\section{Correction to Fig.~3 of Paper~I}
\label{app:correction}

\begin{figure}[t]
\centering
\includegraphics[width=0.62\linewidth]{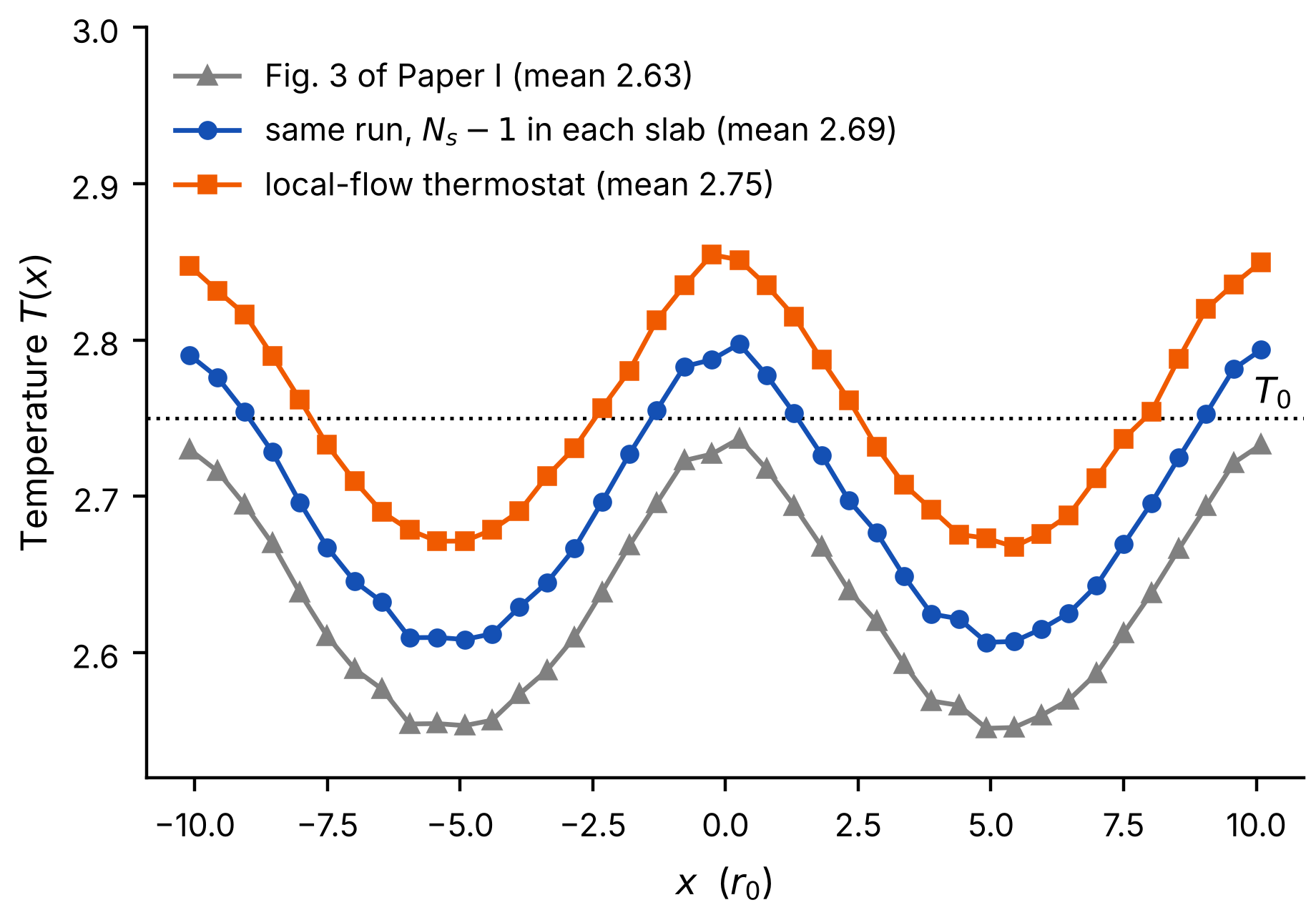}
\caption{Temperature profile of the representative shear run of Paper~I ($N=1872$, $u_p=1$): as published, with the slab correction, and from a new run in which the thermostat measures temperature relative to the local flow velocity.}
\label{fig:correction}
\end{figure}

The temperature profile in Fig.~3 of Paper~I has a mean of $2.63$, although the thermostats were set to $T_0=2.75$. Two effects of similar size explain the difference (Fig.~\ref{fig:correction}).

\textit{Slab average.} Slab temperatures were computed from velocities relative to the slab mean but divided by $N_s$ instead of $N_s-1$. With $N_s\simeq47$, this lowers every point by 2\%. The correction raises the mean to $2.69$. It affects only the plotted temperature, not the simulation.

\textit{Thermostat reference.} The thermostats measured the temperature relative to the imposed velocities $\pm u_p$, not the local flow velocity $u_y(x)$. The variation of the flow within a region was therefore counted as heat. For the parabolic profile,
\begin{align}
\left\langle\left(u_y-u_p\right)^2\right\rangle
&=\langle u_y^2\rangle-u_p^2\\
&=36u_p^2\int_0^1\chi^2(1-\chi)^2d\chi-u_p^2\\
&=\frac{36}{30}u_p^2-u_p^2=\frac{u_p^2}{5},
\end{align}
with $\chi=x/w$. One of three directions carries this excess, so the true temperature is lower than $T_0$ by $mu_p^2/(15\kB)=0.066$ at $u_p=1$. A new run with the thermostat referred to the local flow has a mean of $2.75$, as it should.

The viscosities of Paper~I are not affected in the limit of zero strain rate, where this excess vanishes as $u_p^2$: we find $\nu=1.661\pm0.003$ with the original thermostat and $1.666\pm0.004$ with the new one at $N=1872$. At $u_p=1$, the new thermostat gives $1.612$ instead of $1.645$.

\bibliographystyle{unsrtnat}
\bibliography{references}

\end{document}